\documentclass[11pt]{article}
\usepackage[a4paper,margin=25mm]{geometry}
\usepackage{amsmath,amssymb,amsthm,mathtools,graphicx,booktabs}
\usepackage{xcolor}
\usepackage[hidelinks]{hyperref}
\colorlet{revisioncolor}{red}

\newtheorem{theorem}{Theorem}[section]
\newtheorem{proposition}[theorem]{Proposition}
\newtheorem{lemma}[theorem]{Lemma}
\newtheorem{corollary}[theorem]{{Corollary}}
\theoremstyle{remark}\newtheorem{remark}[theorem]{Remark}
\newcommand{\R}{\mathbb R}\newcommand{\Z}{\mathbb Z}
\newcommand{\sinc}{\operatorname{sinc}}
\newcommand{\supp}{\operatorname{supp}}
\newcommand{\norm}[1]{\lVert#1\rVert}
\title{Optimal Sampling Windows for Bandlimited Signals}
\author {Liang Chen\thanks{Department of Mathematics, Jiujiang University, Jiujiang, 332000, 
 P. R. China. E-mail address: {\it chenliang3@mail2.sysu.edu.cn}. }\quad and \quad Haizhang Zhang\thanks{School of Mathematics (Zhuhai) \& Guangdong Province Key Laboratory of Computational Science, Sun Yat-sen University, Guangzhou, P.R. China. E-mail address: zhhaizh2@sysu.edu.cn.
}}
\date{}
\begin{document}
\maketitle
\begin{abstract}
We study the design of bandlimited sampling kernels by minimizing the
integrated squared tail in a Cauchy--Schwarz bound for the worst-case
$L^2([0,1])$ truncation error. Unlike Knab's classical sampling-window
problem, we optimize over all admissible kernels with a prescribed
flat passband, without imposing a sinc-product representation.
The resulting minimization problem has a unique solution characterized
by a constrained prolate integral equation. By reducing the problem to
entire-function approximation and applying the Eremenko--Yuditskii
asymptotic for polynomial approximation on two intervals, we determine
the sharp logarithmic decay exponent of both the optimal integrated
and uniform squared-tail energies. This exponent is given by an
elliptic integral and is strictly larger than the classical
bandwidth-gap exponent. We further construct explicit kernels as
finite linear combinations of spherical Bessel functions and show
that a polynomial degree growing linearly with the truncation
parameter is sufficient to preserve the sharp integrated-tail decay
rate. Numerical experiments demonstrate that these kernels can
substantially reduce both squared-tail energies relative to Knab's
window, even though only the integrated tail is minimized.
\end{abstract}

\section{Introduction and formulation}
Throughout, $0<\delta<\pi$, $n\ge1$ is an integer, and
$J_n=\{-n+1,\ldots,n\}$. We use the unitary Fourier transform
\[
 \widehat f(\omega)=(2\pi)^{-1/2}\int_{\R}f(t)e^{-it\omega}\,dt,
\]
with the usual $L^2$ extension. For $\rho>0$ and $\sigma\ge0$, let $\mathcal E^{(\rho)}_\sigma$
be the space of entire functions $F$ such that
\[
 \limsup_{r\to\infty}\frac{\log M_F(r)}{r^\rho}\le\sigma,
 \qquad M_F(r)=\max_{|z|=r}|F(z)|.
\]
The zero function is included by convention.
Equivalently, for each
$\varepsilon>0$ there is a constant $C_\varepsilon$ such that
\begin{equation}\label{entire-growth}
 |F(z)|\le C_\varepsilon\exp\big((\sigma+\varepsilon)|z|^\rho\big),
 \qquad z\in\mathbb C.
\end{equation}
For $\rho=1$ these are entire functions of exponential type at
most $\sigma$. For $p=2,\infty$, the Bernstein spaces used here are
\[
 {\cal B}^p_\sigma
 =\{F\in{\cal E}^{(1)}_\sigma: F|_{\R}\in L^p(\R)\}.
\]
We abbreviate $\mathcal B^2_\sigma$ by $B_\sigma$.
By the Paley--Wiener theorem, 
\[
 B_\sigma=\{f\in L^2(\R)\cap C(\R):
                  \supp\widehat f\subseteq[-\sigma,\sigma]\}.
\]

We study sampling of bandlimited signals in this paper. For classical surveys on this subject and its extensions, we
refer to Jerri \cite{jerri} and Unser \cite{unser}.
Recent developments include sampling expansions with improved
convergence based on additional samples \cite{alhammali},
recovery of bandlimited signals from modulo samples \cite{bhandari},
and quantization in time-encoding sampling \cite{naaman}.

Our aim is to approximate $f\in B_\delta$ on
$[0,1]$ from the finite localized oversampling $f(j)$, $j\in J_n$. The Shannon sampling theorem reconstructs $f\in B_\delta$ from all
its integer samples by
\[
 f(x)=\sum_{j\in\Z}f(j)\sinc(x-j),\qquad
 \sinc(t)=\frac{\sin(\pi t)}{\pi t},\quad \sinc(0)=1.
\]
In practice only finitely many samples are available. Direct truncation
has a worst-case uniform error bounded by $O(n^{-1/2})$, \cite{Micchelli-Xu-Zhang}. Oversampling
($\delta<\pi$) permits much faster convergence by regularization.
A regularized Shannon sampling formula has the form
\begin{equation}\label{regshannon}
 S_{n,\psi}f(x)=\sum_{j\in J_n}f(j)\sinc(x-j)\psi_{n,\delta}(x-j).
\end{equation}
For comparison, denote its worst-case uniform error on $[0,1]$ by
\[
 {\cal E}^{\infty}(S_{n,\psi})=
 \sup_{f\in B_\delta,\ \norm{f}_2\le1}
 \norm{f-S_{n,\psi}f}_{L^\infty([0,1])}.
\]
The following representative regularization
methods and achievable rates are summarized in \cite[(1.1)--(1.3)]{hz}, where
the parameters in the windows are chosen appropriately for $n,\delta$.
Here and below the constants in these classical bounds may depend on
the fixed bandwidth $\delta$. {\bf For simplicity, we always write $a=\pi-\delta$}.

\begin{center}
\small
\begin{tabular}{@{}lll@{}}
\toprule
Method & Regularization factor $\psi_{n,\delta}(t)$ &
 Uniform error bound\\
\midrule
Sinc \cite{jagerman}
 & $\sinc^m(at/(m\pi))$
 & $O_\delta(n^{-1}e^{-an/e})$\\[3pt]
Gaussian \cite{qian,chenzhang}
 & $\exp(-t^2/(2r^2))$
 & $O_\delta(n^{-1/2}e^{-an/2})$\\[3pt]
Sinh \cite{kpt,kpt25,chenlinzhang}
 & $\dfrac{\sinh(\beta\sqrt{1-t^2/n^2})}{\sinh\beta}$ 
 & $O_\delta(n^{-1/2}e^{-an})$\\[3pt]
 Cosh \cite{knab}& $\sinc(t)
 \frac{\cosh(a\sqrt{n^2-t^2})}{\cosh(an)}$&$O_\delta(n^{-1/2}e^{-an})$\\
\bottomrule
\end{tabular}
\end{center}
This study is mainly motivated by the elegant work of Knab \cite{knab}.

\subsection*{Knab's optimal sampling-window: minimizing the tail amplitude}
An earlier approach to exponential approximation, due to Knab
\cite{knab}, starts with an exact infinite sampling formula rather
than directly regularizing a finite sum. Knab's Theorem 2 implies
\[
 f(x)=\sum_{j\in\Z}f(j)\sinc(x-j)\psi(x-j),
 \qquad f\in B_\delta,
\]
for every $\psi\in\mathcal B^\infty_a$ with $\psi(0)=1$.

In his original central-interpolation setting, Knab retains samples
with indices $-N,\ldots,N$ and reconstructs for $|x|\le1/2$. He sought a window that decays rapidly at infinity by solving the minimax problem
\begin{equation}\label{knabproblem}
 \inf_{\substack{\psi\in\mathcal B^\infty_a\\\psi(0)=1}}
 \sup_{|t|\ge N}|\psi(t)|.
\end{equation}
This minimizes a pointwise envelope for the multiplier, not the
actual truncation error or its squared-tail energy. The minimax
solution, attributed by Knab to van der Maas, is
\[
 \psi^K_{N,\delta}(t)=
 \frac{\cosh(a\sqrt{N^2-t^2})}{\cosh(aN)},\qquad
 \sup_{|t|\ge N}|\psi^K_{N,\delta}(t)|=\frac1{\cosh(aN)}.
\]
For our sampling geometry we take $N=n$, so the corresponding kernel is
\begin{equation}\label{knab}
 \phi^{K}_{n,\delta}(t)=\sinc(t)
 \frac{\cosh(a\sqrt{n^2-t^2})}{\cosh(an)}.
\end{equation}
The numerator is interpreted by its power series (and equals
$\cos(a\sqrt{t^2-n^2})$ for $|t|>n$). For $x\in[0,1]$ and
$j\notin J_n$ one has $|x-j|\ge n$. Consequently,
\begin{align*}
 \biggl|f(x)-\sum_{j\in J_n}f(j)\phi^K_{n,\delta}(x-j)\biggr|
 &\le \frac{\norm f_2}{\cosh(an)}
 \biggl(\sum_{j\notin J_n}|\sinc(x-j)|^2\biggr)^{1/2}.
\end{align*}
Here with $\|\cdot\|_2$ denoting the standard $L^2$-norm on $\R$, we used the Parseval identity in $B_\delta$:
$$
\sum_j|f(j)|^2=\norm f_2^2,\ \ f\in B_\delta.
$$
This yields the
same order $O_\delta(n^{-1/2}e^{-an})$ as the sinh regularization
bound.

\subsection*{A new optimal sampling-window: minimizing the squared-tail energy}

Our approach differs in two respects. First, we allow every
bandlimited kernel giving exact reconstruction, not just kernels
of the form $\sinc(t)\psi(t)$. Second, we minimize the integrated
squared tail of the kernel, which directly controls the worst-case
$L^2([0,1])$ reconstruction error. This leads to a quadratic
variational problem instead of \eqref{knabproblem}. By solving this problem, we obtain a sampling window whose
Cauchy--Schwarz bound for the worst-case recovery error decays
at an exponential rate strictly greater than $\pi-\delta$, improving Knab's sampling window.

We first find a larger class of windows that allow exact reconstruction in $B_\delta$.

\begin{lemma}\label{admissible}
Set $\Delta=2\pi-\delta$. For $\phi\in B_\Delta$, the identity
\begin{equation}\label{sampling}
 f(x)=\sum_{j\in\Z}f(j)\phi(x-j),\ x\in\R,
\end{equation}
holds for every $ f\in B_\delta$ if and only if $\widehat\phi=(2\pi)^{-1/2}$ a.e.\ on
$[-\delta,\delta]$. The series then converges absolutely and uniformly.
\end{lemma}
\begin{proof}
The results follow immediately from taking the Fourier transform on both sides of \eqref{sampling}.
\end{proof}

By Lemma \ref{admissible}, introduce the closed affine class
\[
 {\cal A}_\delta=\{\phi\in B_\Delta:
 \sqrt{2\pi}\widehat\phi=1\text{ a.e.\ on }[-\delta,\delta]\}.
\]
No cardinal interpolation or sinc-product condition is imposed. For $\phi\in{\cal A}_\delta$,
our primary recovery error is
\begin{equation}\label{error}
 {\cal E}_n(\phi)=
 \sup_{\substack{f\in B_\delta\\\norm{f}_2\le1}}
 \biggl(\int_0^1\Bigl|
 f(x)-\sum_{j\in J_n}f(j)\phi(x-j)\Bigr|^2dx\biggr)^{1/2}.
\end{equation}
Note that this $L^2$-error is not larger than the $L^\infty$-error. Using exact reconstruction and Cauchy--Schwarz, we obtain
\begin{equation}
 \biggl|f(x)-\sum_{j\in J_n}f(j)\phi(x-j)\biggr|^2
 =\biggl|\sum_{j\notin J_n} f(j)\phi(x-j)\biggr|^2\notag\le \norm{f}_2^2\sum_{j\notin J_n}|\phi(x-j)|^2.\label{pointcs}
\end{equation}
Integration over $[0,1]$ gives the crucial identity and bound
\begin{align}
 \int_0^1\sum_{j\notin J_n}|\phi(x-j)|^2\,dx
 &=\sum_{j\notin J_n}\int_{-j}^{1-j}|\phi(t)|^2\,dt =\int_{|t|\ge n}|\phi(t)|^2\,dt,\label{avg}\\
 {\cal E}_n(\phi)^2&\le\int_{|t|\ge n}|\phi(t)|^2\,dt.\label{cs}
\end{align}
Thus the natural optimization problem for the
Cauchy--Schwarz upper bound of \eqref{error} is
\begin{equation}\label{objectives}
 \displaystyle
 \Lambda_{n,\delta}=\inf_{\phi\in{\cal A}_\delta}
 \int_{|t|\ge n}|\phi(t)|^2\,dt.
\end{equation}
This is our main objective. In particular, if $\phi^*_{n,\delta}$
attains the infimum, then
${\cal E}_n(\phi^*_{n,\delta})\le\sqrt{\Lambda_{n,\delta}}$.

For comparison with the uniform-error literature, define also
\[
 Q_n(\phi)=\sup_{0\le x\le1}\sum_{j\notin J_n}|\phi(x-j)|^2,
 \qquad \Gamma_{n,\delta}=\inf_{\phi\in{\cal A}_\delta}Q_n(\phi).
\]
By \eqref{pointcs}, the worst-case uniform error is bounded by
$\sqrt{Q_n(\phi)}$, and \eqref{cs} gives
$\Lambda_{n,\delta}\le\Gamma_{n,\delta}$. Although the uniform
criterion is secondary in this work, we will show that it has
the same sharp exponential rate as the primary objective.

\section{The constrained prolate problem and the optimal window}
To determine the optimal window, we solve the minimization problem \eqref{objectives} for fixed
$n$ and $\delta$. We first reformulate it into a constrained prolate problem.

Let
\[
 I_\Delta=[-\Delta,\Delta],\qquad \Delta=2\pi-\delta,\qquad D=[-\delta,\delta],
 \qquad S=I_\Delta\setminus D.
\]
All inner products on frequency intervals are the usual $L^2$ inner
products. Put
$h=\sqrt{2\pi}\widehat\phi|_{I_\Delta}$ and extend $h$ by zero outside
$I_\Delta$. By Lemma \ref{admissible}, admissibility is equivalent
to $h|_D=1$ almost everywhere. The inverse Fourier formula gives
\begin{equation}\label{inverseh}
 \phi(t)=\frac1{2\pi}\int_{I_\Delta}h(\omega)e^{it\omega}\,d\omega .
\end{equation}
Thus the only unknown in the optimization is the transition response
$h|_S\in L^2(S)$.

In the terminology of signal processing, $D=[-\delta,\delta]$ is
called the \emph{passband}, where $h=1$ almost everywhere. The
\emph{stopband} is $(-\infty,-\Delta]\cup[\Delta,\infty)$, where
$h=0$ almost everywhere. The two intervening intervals
$(-\Delta,-\delta)$ and $(\delta,\Delta)$ are called the
\emph{transition bands}. The response on the transition bands is not prescribed
and is the quantity to be optimized.

\begin{figure}[!ht]
 \centering
 \includegraphics[width=.90\linewidth]{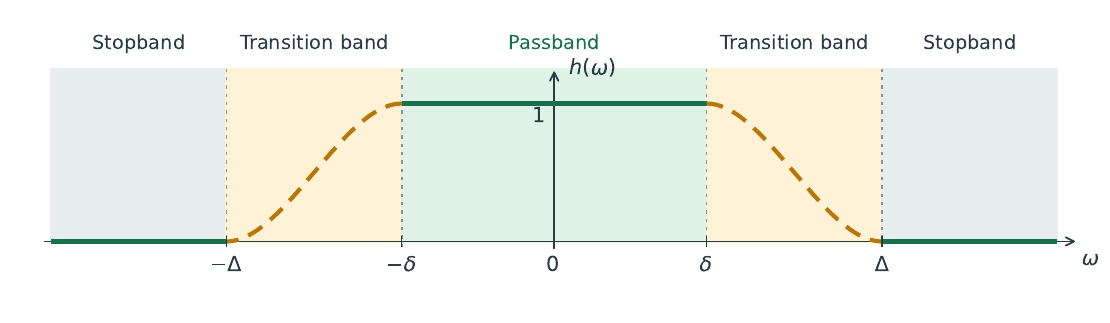}
 \caption{Passband, stopband and transition bands of the
 normalized frequency response $h$.}
 \label{fig:frequency-bands}
\end{figure}

\subsection{The tail-energy quadratic form}
By Plancherel's theorem,
$\norm{\phi}_2^2=(2\pi)^{-1}\norm h_{L^2(I_\Delta)}^2$.
On the other hand, substituting \eqref{inverseh} and interchanging
the integrals gives
\begin{align*}
 \int_{-n}^n|\phi(t)|^2\,dt
 &=\frac1{4\pi^2}\int_{I_\Delta}\int_{I_\Delta}
 h(\eta)\overline{h(\omega)}
 \biggl(\int_{-n}^ne^{it(\eta-\omega)}\,dt\biggr)d\eta\,d\omega\\
 &=\frac1{2\pi}\int_{I_\Delta}\int_{I_\Delta}
 k_n(\omega-\eta)h(\eta)\overline{h(\omega)}\,d\eta\,d\omega,
\end{align*}
where
\[
 k_n(u)=
 \begin{cases}
 \sin(nu)/(\pi u),&u\ne0,\\
 n/\pi,&u=0.
 \end{cases}
\]
Fubini's theorem applies because $I_\Delta$ is bounded and
$h\in L^2(I_\Delta)\subset L^1(I_\Delta)$.
Define the concentration operator
\begin{equation}\label{concentration}
 ({\cal K}_nh)(\omega)=\int_{I_\Delta}k_n(\omega-\eta)h(\eta)\,d\eta,
 \qquad \omega\in I_\Delta.
\end{equation}
This is the classical prolate concentration operator of Slepian and
Pollak \cite{slepian}, acting here on the frequency variable.
Subtracting the interior energy from the total energy yields
\begin{equation}\label{tailquadratic}
 \int_{|t|\ge n}|\phi(t)|^2\,dt
 =\frac1{2\pi}\langle (I-{\cal K}_n)h,h\rangle,
\end{equation}
where $I$ denotes the identity operator. In particular,
\begin{equation}\label{affineprolate}
 2\pi\Lambda_{n,\delta}
 =\inf_{\substack{h\in L^2(I_\Delta)\\h|_D=1}}
 \langle (I-{\cal K}_n)h,h\rangle.
\end{equation}
The difference from the usual prolate eigenvalue problem is that we
prescribe the response on $D$, rather than impose a normalization
on the total energy.

\begin{lemma}\label{coercive}
The operator ${\cal K}_n$ is compact, self-adjoint and positive, with
$\norm{{\cal K}_n}<1$. Consequently,
\[
 \langle (I-{\cal K}_n)h,h\rangle
 \ge (1-\norm{{\cal K}_n})\norm{h}_{L^2(I_\Delta)}^2.
\]
\end{lemma}
\begin{proof}
The real symmetric continuous kernel in \eqref{concentration} is
square integrable on $I_\Delta\times I_\Delta$, so the operator is
self-adjoint and Hilbert--Schmidt, hence compact. For arbitrary $h$,
let $\phi$ be given by \eqref{inverseh}. The preceding energy identity
shows that
\[
 0\le \langle{\cal K}_nh,h\rangle
 =2\pi\int_{-n}^n|\phi(t)|^2\,dt
 \le 2\pi\norm{\phi}_2^2=\norm h_2^2.
\]
Thus ${\cal K}_n$ is positive and $\norm{{\cal K}_n}\le1$.
If equality held, compactness and positivity would give a nonzero
eigenfunction $h$ with ${\cal K}_nh=h$. By \eqref{tailquadratic},
its inverse transform would vanish almost everywhere outside
$[-n,n]$. Since $\phi$ is continuous and extends to an entire function
by \eqref{inverseh}, it would vanish identically, contradicting
$h\ne0$. The strict inequality and the stated coercivity follow.
\end{proof}

\subsection{The Fredholm equation and the optimal window}
For $A,B\in\{D,S\}$, let ${\cal K}_{AB}:L^2(B)\to L^2(A)$ denote
the block operator
\[
 ({\cal K}_{AB}v)(\omega)=\int_B k_n(\omega-\eta)v(\eta)\,d\eta,
 \quad \omega\in A.
\]
With respect to $L^2(I_\Delta)=L^2(D)\oplus L^2(S)$,
the operator ${\cal K}_n$ has blocks ${\cal K}_{DD}$,
${\cal K}_{DS}$, ${\cal K}_{SD}$ and ${\cal K}_{SS}$.
Write $h=(\mathbf1_D,v)$, where $v=h|_S$ and $\mathbf1_D$ here denotes
the constant one function on $D$. Set
\[
 T=I_S-{\cal K}_{SS},\qquad
 b_n={\cal K}_{SD}\mathbf1_D,\qquad
 C_n=\langle (I_D-{\cal K}_{DD})\mathbf1_D,\mathbf1_D\rangle.
\]
Here $I_D,I_S$ are the identity operators on the respective spaces.
Since ${\cal K}_{DS}={\cal K}_{SD}^*$, expansion of the quadratic form
in \eqref{affineprolate} gives
\begin{equation}\label{expandedquad}
 2\pi\Lambda_{n,\delta}
 =\inf_{v\in L^2(S)}
 \bigl\{C_n-2\operatorname{Re}\langle v,b_n\rangle
             +\langle Tv,v\rangle\bigr\}.
\end{equation}

\begin{theorem}\label{fred}
The infimum defining $\Lambda_{n,\delta}$ is attained by a unique
real, even kernel $\phi^*$. Its normalized frequency response is one
on $D$, zero outside $I_\Delta$, and on $S$ is given by
\begin{equation}\label{fredholm}
 h_S^*=(I_S-{\cal K}_{SS})^{-1}{\cal K}_{SD}\mathbf1_D.
\end{equation}
The minimum value satisfies
\begin{equation}\label{minimumprolate}
 2\pi\Lambda_{n,\delta}
 = C_n-\langle T^{-1}b_n,b_n\rangle.
\end{equation}
Moreover, for every admissible response $h=(\mathbf1_D,v)$ and its
corresponding kernel $\phi$,
\begin{equation}\label{energygap}
 2\pi\biggl(\int_{|t|\ge n}|\phi(t)|^2\,dt-\Lambda_{n,\delta}\biggr)
 =\langle T(v-h_S^*),v-h_S^*\rangle .
\end{equation}
\end{theorem}
\begin{proof}
The operator ${\cal K}_{SS}$ is a compression of ${\cal K}_n$, so
$\norm{{\cal K}_{SS}}\le\norm{{\cal K}_n}<1$.
Hence $T$ is bounded, self-adjoint, strictly positive and invertible,
with inverse given by the norm-convergent Neumann series
$\sum_{\ell=0}^{\infty}{\cal K}_{SS}^{\ell}$.

For a real parameter $\varepsilon$ and any $q\in L^2(S)$, replace
$v$ in \eqref{expandedquad} by $v+\varepsilon q$. The change in the
objective inside braces is
\[
 2\varepsilon\operatorname{Re}\langle Tv-b_n,q\rangle
 +\varepsilon^2\langle Tq,q\rangle .
\]
At a minimizer the first-order term vanishes for every $q$. Taking
$q=Tv-b_n$ gives $Tv=b_n$. Since $T$ is invertible, there is exactly
one stationary point $v^*=T^{-1}b_n$.
Conversely, substitution of $v=v^*+q$ into \eqref{expandedquad}
cancels the linear terms and gives
\[
 C_n-2\operatorname{Re}\langle v,b_n\rangle+\langle Tv,v\rangle
 =C_n-\langle T^{-1}b_n,b_n\rangle+\langle Tq,q\rangle.
\]
Strict positivity of $T$ proves global minimality, uniqueness,
\eqref{minimumprolate} and \eqref{energygap}. The frequency
response $h^*$ is invariant under conjugation and reflection
$\omega\mapsto-\omega$, because these transformations preserve the
constraint and the objective. Uniqueness therefore implies that
$h^*$, and consequently $\phi^*$, are real and even.
\end{proof}

In integral form, \eqref{fredholm} reads as a Fredholm equation
\begin{equation}\label{fredexplicit}
 h_S^*(\omega)-\int_S k_n(\omega-\eta)h_S^*(\eta)\,d\eta
 =\int_{-\delta}^{\delta}k_n(\omega-\eta)\,d\eta,\quad \omega\in S.
\end{equation}
The right-hand side is explicitly
\[
 b_n(\omega)=\frac{\operatorname{Si}(n(\omega+\delta))
                      -\operatorname{Si}(n(\omega-\delta))}{\pi},
 \qquad \operatorname{Si}(z)=\int_0^z\frac{\sin u}{u}\,du .
\]
By evenness we may solve on just the positive transition interval
$[\delta,\Delta]$, replacing the kernel on the left of
\eqref{fredexplicit} by $k_n(\omega-\eta)+k_n(\omega+\eta)$ and
integrating over $\eta\in[\delta,\Delta]$. Inserting the solution
into \eqref{inverseh} gives the optimal window
\begin{equation}\label{exactwindow}
 \displaystyle
 \phi^*(t)=\frac{\sin(\delta t)}{\pi t}
 +\frac1\pi\int_\delta^\Delta h_S^*(\omega)\cos(t\omega)\,d\omega.
\end{equation}
The value at $t=0$ is understood by continuity. In particular,
\eqref{cs} and \eqref{minimumprolate} give the recovery error bound
\[
 {\cal E}_n(\phi^*)\le
 \sqrt{\frac{C_n-\langle T^{-1}b_n,b_n\rangle}{2\pi}}.
\]
We estimate this error in the next section via entire-function approximation.

\section{Entire-function approximation and the sharp exponent}\label{sec:exponent}
The constrained prolate equation gives the exact minimizer, but
does not directly reveal how fast its tail decays. We first express
the minimum as a best approximation problem on the prescribed
passband and stopband. We then identify the sharp exponential rate
using uniform entire-function approximation and transfer estimates.
The technical approximation lemmas are collected in Appendix~\ref{app:exponent}.

Set $E=D\cup(-\infty,-\Delta]\cup[\Delta,\infty)$.
Here the argument of functions in $B_n$ is the frequency variable
$\omega$.

\begin{lemma}\label{equiv}
The optimization problem \eqref{objectives} has the exact dual-variable formulation
\begin{equation}\label{equivalence}
 2\pi\Lambda_{n,\delta}
 =\inf_{F\in B_n}\int_E|F(\omega)-\mathbf1_D(\omega)|^2\,d\omega .
\end{equation}
\end{lemma}

\begin{proof}
Let
\[
 V_n=\{g\in L^2(\R):g=0\text{ a.e. on }
 \R\setminus[-n,n]\}.
\]
Then $V_n$ is a closed subspace of $L^2(\R)$. One has
\[
 \int_{|t|\ge n}|\phi(t)|^2\,dt
 =\min_{g\in V_n}\norm{\phi-g}_2^2.
\]
It follows from the definition of $\Lambda_{n,\delta}$
that
\begin{equation}\label{tail-distance}
 \Lambda_{n,\delta}
 =\inf_{\phi\in{\cal A}_\delta}
  \inf_{g\in V_n}\norm{\phi-g}_2^2.
\end{equation}

Put $h=\sqrt{2\pi}\widehat\phi$ and
$F=\sqrt{2\pi}\widehat g$. By Plancherel's theorem,
\[
 2\pi\norm{\phi-g}_2^2=\norm{h-F}_2^2.
\]
Moreover, by the definition of ${\cal A}_\delta$,
the set of admissible normalized responses is
\[
 {\cal H}_\delta=
 \{h\in L^2(\R):
 h|_D=1,\quad
 h|_{\R\setminus I_\Delta}=0
 \text{ a.e.}\}.
\]
The restriction of $h$ to $S=I_\Delta\setminus D$
is arbitrary in $L^2(S)$.

By the $L^2$ Paley--Wiener theorem,
the map $g\mapsto\sqrt{2\pi}\widehat g$
maps $V_n$ onto $B_n$. Thus \eqref{tail-distance} becomes
\begin{align*}
 2\pi\Lambda_{n,\delta}
 &=\inf_{h\in{\cal H}_\delta}
   \inf_{F\in B_n}\norm{h-F}_2^2=\inf_{F\in B_n}
   \inf_{h\in{\cal H}_\delta}\norm{h-F}_2^2.
\end{align*}
Now fix $F\in B_n$. For every
$h\in{\cal H}_\delta$, we have
\begin{align*}
 \norm{h-F}_2^2
 &=\int_D|1-F(\omega)|^2\,d\omega+\int_S|h(\omega)-F(\omega)|^2\,d\omega+\int_{|\omega|\ge\Delta}
             |F(\omega)|^2\,d\omega.
\end{align*}
Since $h|_S$ is arbitrary in $L^2(S)$, the minimum
over $h\in{\cal H}_\delta$ is attained at
\[
 h_F(\omega)=
 \begin{cases}
  1,&|\omega|\le\delta,\\
  F(\omega),&\delta<|\omega|<\Delta,\\
  0,&|\omega|\ge\Delta.
 \end{cases}
\]
In particular,
\begin{align*}
 \inf_{h\in{\cal H}_\delta}\norm{h-F}_2^2
 &=\int_D|1-F(\omega)|^2\,d\omega+\int_{|\omega|\ge\Delta}
             |F(\omega)|^2\,d\omega=\int_E|F(\omega)-\mathbf1_D(\omega)|^2\,d\omega.
\end{align*}
Taking the infimum over $F\in B_n$ proves
\eqref{equivalence}.
\end{proof}

We next introduce a uniform approximation problem that determines
the exponential decay rate in \eqref{equivalence}. The key idea is
to relate this problem to the best uniform approximation of
$\operatorname{sgn}(x)$ by entire functions of prescribed order
and type on two intervals, as studied by Eremenko and Yuditskii
\cite{ey}. The proofs of the following lemma and the main theorem of this
section require several technical arguments. To maintain the flow
of the presentation, we collect these arguments in six auxiliary
lemmas in the appendix.

For $0<d<b$, put
\[
 E_{d,b}=[-d,d]\cup\{|\omega|\ge b\},\qquad
 \epsilon_N(d,b)=\inf_{F\in{\cal B}^\infty_N}
 \sup_{\omega\in E_{d,b}}|F(\omega)-\mathbf1_{[-d,d]}(\omega)|.
\]
Also, with
\[
 w_{d,b}(s)=\frac{1}{\sqrt{(s^2-d^2)(b^2-s^2)}},
 \qquad
 c=\left(
 \frac{\int_d^b s^2w_{d,b}(s)\,ds}
      {\int_d^b w_{d,b}(s)\,ds}
 \right)^{1/2},
\]
define
\begin{equation}\label{gamma}
 \gamma(d,b)=\int_d^c(c^2-s^2)w_{d,b}(s)\,ds.
\end{equation}
In particular, we set $\gamma_\delta=\gamma(\delta,\Delta)$.

\begin{lemma}\label{EY}
For fixed $0<d<b$,
\[
 \epsilon_N(d,b)\asymp_{d,b}N^{-1/2}e^{-N\gamma(d,b)}
 \qquad(N\to\infty).
\]
Moreover, $\gamma(d,b)>(b-d)/2$, and $\gamma$ is continuous
for $0<d<b$. In particular, $\gamma_\delta>\pi-\delta$.
\end{lemma}
\begin{proof}
The argument consists of three steps.

\emph{1. Reduction to sign approximation.}
Set $L=\sqrt{(b^2-d^2)/2}$ and $A=(b^2+d^2)/(b^2-d^2)$.
The quadratic change of variable $u=(\omega/L)^2-A$ maps
the passband onto $[-A,-1]$ and the stopband onto $[1,\infty)$.
Lemma~\ref{app:ey-reduction} shows that
the best error equals one half of the error for sign approximation
on these two intervals by functions in $\mathcal E^{(1/2)}_{NL}$.
Applying Eremenko and Yuditskii \cite[Theorem 9.4]{ey} gives
\[
 \epsilon_N(d,b)\asymp_{d,b}N^{-1/2}e^{-NL\eta_A},
\]
where $\eta_A$ is the maximum on $[-1,1]$ of the Martin function
of $\mathbb C\setminus([-A,-1]\cup[1,\infty))$ normalized
by $M_A(-r)\sim\sqrt r$.

\emph{2. Identification of the exponent.}
Lemma~\ref{app:martin} constructs the corresponding Martin
function in the original variable and proves
$L\eta_A=\gamma(d,b)$, yielding the asserted asymptotic order.

\emph{3. Strict improvement.}
Lemma~\ref{app:strict} compares this Martin function with that
of the one-gap domain and proves $\gamma(d,b)>(b-d)/2$ as well
as continuity in the endpoints. Since
$\Delta-\delta=2(\pi-\delta)$, the final assertion follows.
\end{proof}

Lemma~\ref{EY} concerns the uniform norm on an unbounded set,
whereas \eqref{equivalence} concerns the $L^2$ norm.
Neither estimate follows immediately from the other. The next
theorem establishes that the two approximation problems have
the same logarithmic decay exponent, and also treats the uniform
discrete squared tail defined in Section~1.

\begin{theorem}\label{main}
For each fixed $0<\delta<\pi$,
\begin{equation}\label{logas}
 \lim_{n\to\infty}-\frac{\log\Lambda_{n,\delta}}{2n}
 =\lim_{n\to\infty}-\frac{\log\Gamma_{n,\delta}}{2n}
 =\gamma_\delta>\pi-\delta.
\end{equation}
More precisely, for every $0<\beta<\gamma_\delta$ there exist real
even kernels $\phi_n\in{\cal A}_\delta$ satisfying
\begin{equation}\label{improved}
 Q_n(\phi_n)\le C_{\delta,\beta}e^{-2\beta n},\qquad
 {\cal E}_n(\phi_n)\le C'_{\delta,\beta}e^{-\beta n}.
\end{equation}
In particular, for the exact continuous-tail minimizer
$\phi^*_{n,\delta}$ and any $\pi-\delta<\beta'<\gamma_\delta$,
\[
 {\cal E}_n(\phi^*_{n,\delta})
    =O_{\delta,\beta'}(n^{-1/2}e^{-\beta'n}).
\]
\end{theorem}
\begin{proof}
We separate the construction of kernels with rapidly decaying tails
from the lower bound on the optimal tail.

\emph{Upper bounds.}
Fix $0<\beta<\gamma_\delta$.
Lemma~\ref{app:weighted} constructs a real even $F_n\in B_n$ with
\[
 \int_E(1+\omega^2)|F_n-\mathbf1_D|^2\,d\omega
 \le C_{\delta,\beta}e^{-2\beta n}.
\]
The weight is included to control the sampled tail as well as the
continuous tail. As in Lemma~\ref{equiv}, prescribe the normalized
frequency response to be $1$ on $D$, $F_n$ on $S$, and $0$
elsewhere. The resulting admissible kernel is
\begin{equation}\label{construct}
 \phi_n(t)=\frac{\sin(\delta t)}{\pi t}
 +\frac1\pi\int_\delta^\Delta F_n(\omega)\cos(t\omega)\,d\omega.
\end{equation}
Lemma~\ref{app:sample} transfers the weighted error to
$Q_n(\phi_n)\le C_{\delta,\beta}e^{-2\beta n}$.
By \eqref{pointcs} and the definitions of the minima,
\[
 {\cal E}_n(\phi_n)^2\le Q_n(\phi_n),\qquad
 0<\Lambda_{n,\delta}\le\Gamma_{n,\delta}
          \le Q_n(\phi_n).
\]
This proves \eqref{improved}. Taking logarithms and then letting
$\beta\uparrow\gamma_\delta$ yields
\[
 \gamma_\delta\le\liminf_{n\to\infty}
 -\frac{\log\Gamma_{n,\delta}}{2n}
 \le\liminf_{n\to\infty}-\frac{\log\Lambda_{n,\delta}}{2n}.
\]

\emph{Lower bound on the continuous tail.}
For any fixed $0<s<\delta$, Lemma~\ref{app:lower} gives
\[
 \epsilon_n(\delta-s,\Delta+s)
 \le\sqrt{\pi/s}\,\sqrt{\Lambda_{n,\delta}}.
\]
Thus a very small mean-square error on $E$ would imply a
comparably small uniform error on slightly smaller prescribed bands.
Applying Lemma~\ref{EY} with endpoints $\delta-s,\Delta+s$ gives
\[
 \limsup_{n\to\infty}-\frac{\log\Lambda_{n,\delta}}{2n}
 \le\gamma(\delta-s,\Delta+s).
\]
Continuity (Lemma~\ref{app:strict}) permits $s\downarrow0$.
Using $\Lambda_{n,\delta}\le\Gamma_{n,\delta}$, both limits in
\eqref{logas} follow by squeezing.

Finally, choose $\beta'<\beta<\gamma_\delta$ in the upper
bound. By \eqref{cs} and the optimality of $\phi^*_{n,\delta}$,
$\mathcal E_n(\phi^*_{n,\delta})\le\sqrt{\Lambda_{n,\delta}}
=O_{\delta,\beta}(e^{-\beta n})$.
Since $e^{-(\beta-\beta')n}=O(n^{-1/2})$, this proves the last claim.
\end{proof}

\begin{remark}

Recently, Huang and Zhang \cite{hz} established the unrestricted optimal
\emph{uniform} recovery rate
\begin{equation}\label{rho}
 \rho_{n,\delta}\asymp n^{-1/2}
 \bigl(\tan(\delta/4)\bigr)^{2n+1/2}.
\end{equation}
This benchmark concerns all recovery algorithms, not just sampling
kernels, and a different error norm from our primary $L^2$ criterion.
The known uniform bounds above also
hold for the $L^2$ error on the unit interval. Equation \eqref{rho} implies
$\gamma_\delta\le 2\log\cot(\delta/4)$ by comparison with the uniform-error bound $\sqrt{Q_n(\phi_n)}$ in
\eqref{improved}. 
\end{remark}

\begin{table}[ht]
\centering
\begin{tabular}{rrrr}
\toprule
$\delta/\pi$ & $\pi-\delta$ & $\gamma_\delta$ &
$2\log\cot(\delta/4)$\\
\midrule
0.10&2.827433&3.354119&5.084181\\
0.25&2.356194&2.587277&3.229782\\
0.50&1.570796&1.626276&1.762747\\
0.75&0.785398&0.791709&0.806399\\
\bottomrule
\end{tabular}
\caption{Classical, optimized squared-tail, and unrestricted recovery
exponents. }

\end{table}

\section{{Explicit sampling windows with improved exponential decay}}
{
Although Theorem~\ref{main} establishes the sharp exponential
decay rate of the optimal squared-tail energy, the exact optimal
window is given by a Fredholm equation. In this section we approximate
its transition response by polynomials, obtaining windows expressed
as finite linear combinations of spherical Bessel functions. We
establish an explicit degree bound that guarantees the same
exponential decay rate as the exact optimal window.
}

\subsection{Polynomial approximation of the optimal window}
Let $L_k$ denote the Legendre polynomial of degree $k$ on $[-1,1]$, normalized by $L_k(1)=1$. An orthonormal basis for
the polynomials of degree at most $m$ on $[\delta,\Delta]$ is
$\{p_k\}_{k=0}^m$, where
\[
 p_k(\omega)=\sqrt{\frac{2k+1}{2a}}\,L_k\biggl(\frac{\omega-\pi}{a}\biggr),\ \ 
   a=\pi-\delta.
\]
{
For a real polynomial $P_m=\sum_{k=0}^m c_kp_k$ of degree at most $m$,
define the normalized frequency response
\[
 h_m(\omega)=
 \begin{cases}
  1,&|\omega|\le\delta,\\
  P_m(|\omega|),&\delta<|\omega|<\Delta,\\
  0,&|\omega|\ge\Delta.
 \end{cases}
\]
}
The Fourier identity
\[
\int_{-1}^{1}L_k(s)e^{izs}\,ds=2i^kj_k(z)
\]
gives
\begin{equation}\label{explicit}
 \begin{aligned}
 \phi_{n,\delta,m}(t)&=K_\delta(t)+\sum_{k=0}^m c_k v_k(t),
 & K_\delta(t)&=\frac{\sin(\delta t)}{\pi t},\\
 v_k(t)&=\frac{\sqrt{2a(2k+1)}}{\pi}j_k(at)
 \cos(\pi t+k\pi/2),& j_k(z)&=(-z)^k\left(\frac{1}{z}\frac{d}{dz}\right)^k
\frac{\sin z}{z}.
 \end{aligned}
\end{equation}
All kernels of this form are admissible, and the spherical Bessel functions $j_k$ of integer order here are elementary combinations of sine, cosine and rational functions.

We determine the coefficients $\mathbf c=(c_0,\ldots,c_m)^\top$
by minimizing the continuous squared tail
\[
\Lambda_{n,\delta}^{(m)}
=\min_{\mathbf c\in\mathbb R^{m+1}}
\int_{|t|\ge n}
\biggl|K_\delta(t)+\sum_{k=0}^m c_kv_k(t)\biggr|^2\,dt.
\]
By Plancherel's theorem,
$\langle v_k,v_l\rangle_{L^2(\mathbb R)}=\delta_{kl}/\pi$
and $\langle K_\delta,v_k\rangle_{L^2(\mathbb R)}=0$. Thus, with
\[
 A_{kl}=\frac{\delta_{kl}}{\pi}-2\int_0^n v_k(t)v_l(t)\,dt,\qquad
 d_k=-2\int_0^n K_\delta(t)v_k(t)\,dt ,
\]
the unique optimal coefficients and minimum are
\begin{equation}\label{galerkin}
 \mathbf c=-A^{-1}\mathbf d,\qquad
 \Lambda_{n,\delta}^{(m)}=
 \int_{|t|\ge n}|K_\delta(t)|^2dt-\mathbf d^\top A^{-1}\mathbf d.
\end{equation}

\begin{proposition}
For each fixed $n,\delta$, $\Lambda_{n,\delta}^{(m)}\downarrow
\Lambda_{n,\delta}$ and
$\norm{\phi_{n,\delta,m}-\phi^*}_2\to0$ as $m\to\infty$.
\end{proposition}

\begin{proof}
The polynomial subspaces are nested and their union is dense
in $L^2([\delta,\Delta])$. By Theorem~\ref{fred}, the exact
minimizer $\phi^*$ has a real even frequency response.
Hence, by polynomial density and Plancherel's theorem,
$\phi^*$ can be approximated arbitrarily well in
$L^2(\mathbb R)$ by admissible kernels of the form
\eqref{explicit}. It follows that
$\Lambda_{n,\delta}^{(m)}\downarrow\Lambda_{n,\delta}$.

To prove norm convergence, put
\[
 g_m=\phi_{n,\delta,m}-\phi^*.
\]
Since both $\phi_{n,\delta,m}$ and $\phi^*$ are admissible,
$\widehat g_m$ is supported in $S$.
Consequently, $\phi^*+\varepsilon g_m$ is admissible for
every $\varepsilon\in\mathbb R$. The optimality of $\phi^*$
implies that
\[
 \frac{d}{d\varepsilon}
 \biggl.
 \int_{|t|\ge n}|\phi^*(t)+\varepsilon g_m(t)|^2\,dt
 \biggr|_{\varepsilon=0}=0,
\]
and hence
\[
 \operatorname{Re}\int_{|t|\ge n}
 \overline{\phi^*(t)}g_m(t)\,dt=0.
\]
Expanding the squared modulus and using this identity, we obtain
\[
 \begin{aligned}
 \Lambda_{n,\delta}^{(m)}-\Lambda_{n,\delta}
 &=\int_{|t|\ge n}
   \bigl(|\phi^*(t)+g_m(t)|^2-|\phi^*(t)|^2\bigr)\,dt=\int_{|t|\ge n}|g_m(t)|^2\,dt\ge (1-\norm{{\cal K}_n})\norm{g_m}_2^2,
 \end{aligned}
\]
where the last inequality follows from the coercivity estimate
in Lemma~\ref{coercive}. Since $\norm{{\cal K}_n}<1$ and
$\Lambda_{n,\delta}^{(m)}-\Lambda_{n,\delta}\to0$,
we conclude that
$\norm{\phi_{n,\delta,m}-\phi^*}_2=\|g_m\|_2\to0$ as $m\to\infty$.
\end{proof}

\subsection{A quantitative degree bound}

We now prove that a polynomial degree linear in $n$ suffices
to preserve the sharp exponential rate. Write
$g_{n,\delta}=1-\norm{{\cal K}_n}>0$.
\begin{theorem}\label{degreebound}
For every $n\ge1$, $m\ge0$, and $k=m+1$,
\begin{equation}\label{relativegalerkin}
 0\le\frac{\Lambda_{n,\delta}^{(m)}}{\Lambda_{n,\delta}}-1
 \le\frac{16an}{\pi(2k+1)g_{n,\delta}}
 \biggl(\frac{(an/2)^k}{k!}\biggr)^2.
\end{equation}
Let $C>ea/2$ satisfy
\begin{equation}\label{degreecondition}
 C\log\frac{2C}{ea}\ge\Delta.
\end{equation}
For $m_n=\lceil Cn\rceil-1$, one then has
\begin{equation}\label{relativeconv}
 \Lambda_{n,\delta}^{(m_n)}
 =\Lambda_{n,\delta}\bigl(1+O_{\delta,C}(n^{-1/2})\bigr).
\end{equation}
If the inequality in \eqref{degreecondition} is strict,
the relative error
$\Lambda_{n,\delta}^{(m_n)}/\Lambda_{n,\delta}-1$
tends to zero exponentially. In particular, the explicit choice
\begin{equation}\label{explicitdegree}
 m_n=
 \biggl\lceil\Bigl(2\pi-\delta+\frac e2(\pi-\delta)\Bigr)n
 \biggr\rceil-1
\end{equation}
is sufficient to guarantee this exponential convergence.
Consequently, the windows $\phi_{n,\delta,m_n}$ attain the same
sharp exponential decay rate of the squared-tail energy as the
exact optimal windows.
\end{theorem}
\begin{proof}
Put $g^*(t)=\mathbf1_{[-n,n]}(t)\phi^*(t)$ and define
\[
 F^*(\omega)=\sqrt{2\pi}\widehat{g^*}(\omega)
 =\int_{-n}^{n}\phi^*(t)e^{-it\omega}\,dt.
\]
The Fredholm equation \eqref{fredexplicit} gives
$h_S^*=({\cal K}_nh^*)|_S$. Substituting \eqref{inverseh}
into the integral defining $F^*$ and applying Fubini yields
$F^*|_{I_\Delta}={\cal K}_nh^*$. Hence $F^*|_S=h_S^*$ almost
everywhere. The optimal transition response is therefore the restriction
of an entire function of type at most $n$, real and even on the real axis.
Differentiation under the integral and Cauchy--Schwarz give
\begin{equation}\label{derivativebound}
 \sup_{\omega\in\R}|(F^*)^{(k)}(\omega)|
 \le \biggl(\frac{2n^{2k+1}}{2k+1}\biggr)^{1/2}\norm{\phi^*}_2 .
\end{equation}

Interpolate $F^*$ on $[\delta,\Delta]=[\pi-a,\pi+a]$ by a degree
$m=k-1$ polynomial $P_m$ at the Chebyshev nodes
\[
 \omega_j=\pi+a\cos\frac{(2j-1)\pi}{2k},\qquad j=1,\ldots,k.
\]
The nodal polynomial equals $2^{1-k}a^k T_k((\omega-\pi)/a)$,
where $T_k$ is the Chebyshev polynomial of the first kind.
The interpolation remainder formula, $|T_k|\le1$ on $[-1,1]$,
and \eqref{derivativebound} imply
\begin{equation}\label{interpbound}
 \norm{F^*-P_m}_{L^\infty([\delta,\Delta])}
 \le 2\biggl(\frac{2n}{2k+1}\biggr)^{1/2}
       \frac{(an/2)^k}{k!}\norm{\phi^*}_2 .
\end{equation}
Let $\widetilde\phi_m$ be the corresponding admissible kernel, extending
$P_m$ evenly to the negative transition interval. By Galerkin optimality,
\eqref{energygap} and $0<T\le I_S$,
\begin{align*}
 \Lambda_{n,\delta}^{(m)}-\Lambda_{n,\delta}
 &\le\int_{|t|\ge n}|\widetilde\phi_m(t)|^2dt-\Lambda_{n,\delta}\\
 &\le\frac{1}{2\pi}\int_S|P_m(|\omega|)-h_S^*(\omega)|^2d\omega\\
 &\le\frac{16an}{\pi(2k+1)}
     \biggl(\frac{(an/2)^k}{k!}\biggr)^2\norm{\phi^*}_2^2.
\end{align*}
Also, \eqref{tailquadratic} and Lemma \ref{coercive} give
$\Lambda_{n,\delta}\ge g_{n,\delta}\norm{\phi^*}_2^2>0$.
This proves \eqref{relativegalerkin}.

Scaling $I_\Delta$ to $[-1,1]$ identifies $\norm{{\cal K}_n}$ with
the largest eigenvalue $\lambda_0(c)$ of the classical prolate
operator of parameter $c=n\Delta$. By Slepian's asymptotic
\cite{slepian65},
\begin{equation}\label{prolategap}
 g_{n,\delta}=1-\lambda_0(n\Delta)
 \sim 4\sqrt{\pi n\Delta}\,e^{-2n\Delta}.
\end{equation}
The bound $k!\ge(k/e)^k$ and monotonicity of $x\log(2x/(ea))$
for $x\ge ea/2$ imply, when $k=\lceil Cn\rceil$,
\[
 \frac{(an/2)^k}{k!}
 \le\biggl(\frac{ean}{2k}\biggr)^k
 \le\exp\biggl(-Cn\log\frac{2C}{ea}\biggr).
\]
Thus \eqref{relativegalerkin} yields the relative estimate
\[
 \frac{\Lambda_{n,\delta}^{(m_n)}}{\Lambda_{n,\delta}}-1
 =O_{\delta,C}\biggl(n^{-1/2}
 \exp\Bigl[-2n\Bigl(C\log\frac{2C}{ea}-\Delta\Bigr)\Bigr]\biggr).
\]
This proves \eqref{relativeconv}. Finally, $x\log(x/b)\ge x-b$
for $x\ge b>0$. Taking $b=ea/2$ and $C=\Delta+b$ proves
\eqref{explicitdegree} with strict inequality.
\end{proof}


\begin{corollary}\label{finiteimproved}
Fix $0<\delta<\pi$ and take $m_n$ as in \eqref{explicitdegree}. Then
\[
 \lim_{n\to\infty}-\frac{1}{2n}\log\Lambda_{n,\delta}^{(m_n)}
 =\gamma_\delta>\pi-\delta.
\]
Consequently, for every $\pi-\delta<\beta<\gamma_\delta$,
\begin{align*}
 \Lambda_{n,\delta}^{(m_n)}
 &=O_{\delta,\beta,C}(n^{-1}e^{-2\beta n}),\\
 {\cal E}_n(\phi_{n,\delta,m_n})
 &\le\sqrt{\Lambda_{n,\delta}^{(m_n)}}
 =O_{\delta,\beta,C}(n^{-1/2}e^{-\beta n}).
\end{align*}
\end{corollary}
\begin{proof}
The relative convergence \eqref{relativeconv}, monotonicity in $m$,
and Theorem \ref{main} give the logarithmic limit.
Choosing an exponent strictly between $\beta$ and $\gamma_\delta$
and absorbing the factor $n$ gives the stated energy bound. Equation \eqref{cs} proves the recovery-error bound.
\end{proof}

\subsection{Comparison with Knab's window}

For the squared-tail objective, a direct comparison is possible.
Let $\Lambda^K_{n,\delta}=\int_{|t|\ge n}|\phi^K_{n,\delta}(t)|^2dt$.
From \eqref{knab} and the change of variables $t=nu$,
\[
 \Lambda^K_{n,\delta}
 =\frac{2}{\pi^2 n\cosh^2(an)}
 \int_1^\infty
 \frac{\sin^2(\pi nu)\cos^2(an\sqrt{u^2-1})}{u^2}\,du.
\]
The last integral tends to $1/4$ as $n\to\infty$. 
It follows that
\begin{equation}\label{knabtailasymptotic}
 \Lambda^K_{n,\delta}\sim\frac{2}{\pi^2 n}e^{-2an},\ \ n\to\infty.
\end{equation}
Hence for $a<\beta<\gamma_\delta$, Corollary~\ref{finiteimproved}
gives
\[
 \frac{\Lambda_{n,\delta}^{(m_n)}}{\Lambda^K_{n,\delta}}
 =O_{\delta,\beta,C}\bigl(e^{-2(\beta-a)n}\bigr)\longrightarrow0.
\]
Thus the explicit-degree Galerkin kernel eventually has strictly
smaller squared-tail energy than Knab's window, with an exponentially
improving ratio. This comparison is for the Cauchy--Schwarz error
bounds, not a lower bound on Knab's actual recovery operator norm.

\section{Numerical experiments}\label{sec:numerics}
\begin{figure}[!ht]
 \centering
 \includegraphics[width=.92\linewidth]{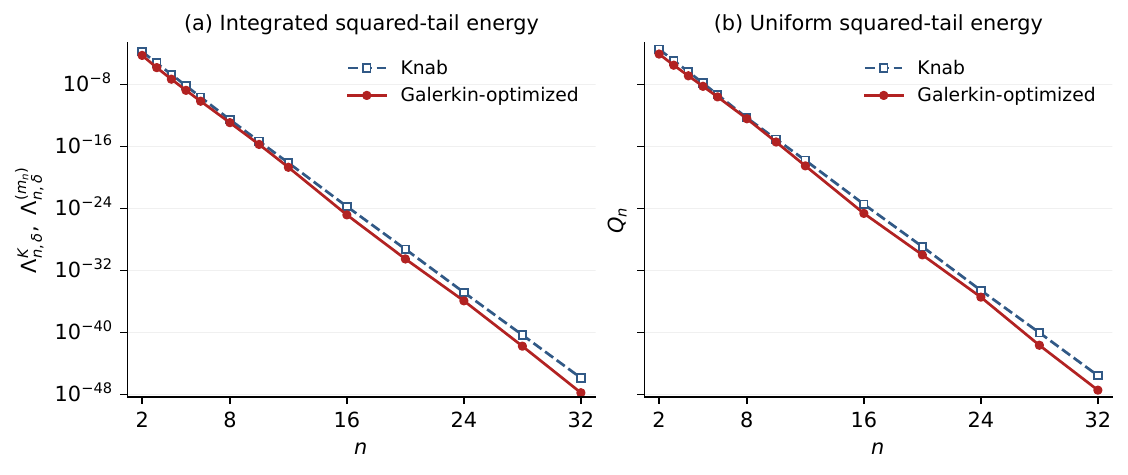}
 \caption{Integrated (left) and uniform (right) squared-tail energies of
 $\phi_{n,\delta,m_n}$ and Knab's window $\phi^K_{n,\delta}$, for $\delta=\pi/2$
 and the degrees in \eqref{explicitdegree}. Both vertical axes are logarithmic.}
 \label{fig:tailenergies}
\end{figure}

{
We now compare the explicit windows constructed in Section~4 with
Knab's window \eqref{knab}. Throughout this section we fix
$\delta=\pi/2$ and choose the polynomial degree according to
\eqref{explicitdegree}, that is,
\[
 m_n=\biggl\lceil\biggl(\frac{3\pi}{2}+\frac{e\pi}{4}\biggr)n
 \biggr\rceil-1.
\]
For each $n$, we compute the coefficients of
$\phi_{n,\delta,m_n}$ by \eqref{galerkin} and compare two quantities:
the integrated squared-tail energies $\Lambda^{(m_n)}_{n,\delta}$
and $\Lambda^K_{n,\delta}$, and the uniform squared-tail energies
\[
 Q^{(m_n)}_{n,\delta}=Q_n(\phi_{n,\delta,m_n}),\qquad
 Q^K_{n,\delta}=Q_n(\phi^K_{n,\delta}),
\]
where $Q_n$ is defined in Section~1. The same Galerkin-optimized
window is used for both comparisons.

For numerical evaluation of the uniform tail of the proposed window,
one can avoid truncating the infinite series defining $Q_n$.
Indeed, for $\phi=\phi_{n,\delta,m}$ the periodic function
$\sum_{j\in\Z}|\phi(x-j)|^2$ has Fourier coefficients
$\int_{\R}|\phi(t)|^2e^{-2\pi i\ell t}\,dt$, $\ell\in\Z$.
Since $\Delta<2\pi$, only the coefficients with $\ell=0,\pm1$
can be nonzero. By Plancherel and the orthonormality and parity of
the Legendre polynomials, the coefficient with $\ell=0$ is
$(\delta+\sum_{k=0}^m c_k^2)/\pi$, while those with
$\ell=\pm1$ are
\[
 \frac{1}{2\pi}\int_\delta^\Delta
 P_m(\omega)P_m(2\pi-\omega)\,d\omega
 =\frac{1}{2\pi}\sum_{k=0}^m(-1)^kc_k^2.
\]
Consequently,
\begin{equation}\label{numericalQ}
 Q_n(\phi)=\max_{0\le x\le1}\biggl\{
 \frac{\delta+\sum_{k=0}^m c_k^2}{\pi}
 +\frac{\cos(2\pi x)}{\pi}\sum_{k=0}^m(-1)^kc_k^2
 -\sum_{j\in J_n}|\phi(x-j)|^2\biggr\}.
\end{equation}


Table~\ref{tab:tailcomparison} reports selected energies and their ratios.
Figure~\ref{fig:tailenergies} plots both energies on logarithmic scales
for all 13 tested values of $n$.
}

\begin{table}[!ht]
\centering
\small
\setlength{\tabcolsep}{3pt}
\begin{tabular}{@{}rrrrrrrr@{}}
\toprule
$n$ & $m_n$ &
$\Lambda^K_{n,\delta}$ & $\Lambda^{(m_n)}_{n,\delta}$ & Ratio &
$Q^K_{n,\delta}$ & $Q^{(m_n)}_{n,\delta}$ & Ratio \\
\midrule
2 & 13 & $1.683\times10^{-4}$ & $5.520\times10^{-5}$ & 0.3280 & $3.360\times10^{-4}$ & $8.241\times10^{-5}$ & 0.2452 \\
4 & 27 & $1.940\times10^{-7}$ & $4.705\times10^{-8}$ & 0.2425 & $4.344\times10^{-7}$ & $1.292\times10^{-7}$ & 0.2975 \\
6 & 41 & $2.275\times10^{-10}$ & $6.795\times10^{-11}$ & 0.2987 & $4.623\times10^{-10}$ & $2.447\times10^{-10}$ & 0.5293 \\
8 & 54 & $2.835\times10^{-13}$ & $1.159\times10^{-13}$ & 0.4089 & $4.896\times10^{-13}$ & $3.740\times10^{-13}$ & 0.7639 \\
12 & 82 & $7.638\times10^{-19}$ & $2.029\times10^{-19}$ & 0.2656 & $1.602\times10^{-18}$ & $3.102\times10^{-19}$ & 0.1936 \\
16 & 109 & $1.765\times10^{-24}$ & $1.465\times10^{-25}$ & 0.0830 & $3.494\times10^{-24}$ & $2.288\times10^{-25}$ & 0.0655 \\
20 & 136 & $5.480\times10^{-30}$ & $3.037\times10^{-31}$ & 0.0554 & $1.167\times10^{-29}$ & $1.013\times10^{-30}$ & 0.0868 \\
24 & 164 & $1.458\times10^{-35}$ & $1.192\times10^{-36}$ & 0.0817 & $2.655\times10^{-35}$ & $3.577\times10^{-36}$ & 0.1347 \\
28 & 191 & $4.678\times10^{-41}$ & $1.694\times10^{-42}$ & 0.0362 & $9.343\times10^{-41}$ & $2.231\times10^{-42}$ & 0.0239 \\
32 & 219 & $1.356\times10^{-46}$ & $1.647\times10^{-48}$ & 0.0121 & $2.738\times10^{-46}$ & $3.596\times10^{-48}$ & 0.0131 \\
\bottomrule
\end{tabular}
\caption{{Integrated and uniform squared-tail energies for
$\delta=\pi/2$ and the degrees $m_n$ given by \eqref{explicitdegree}.
The ratios are the Galerkin-optimized energies divided by Knab's.}}
\label{tab:tailcomparison}
\end{table}

{
For every tested $n$, the Galerkin-optimized window has smaller
integrated and uniform squared-tail energies than Knab's window.
Although the two ratios are not monotone in $n$, their overall
downward trend is evident. At $n=32$, the integrated and uniform
squared-tail energies of the proposed window are approximately
$1.21\%$ and $1.31\%$, respectively, of those of Knab's window.
The integrated-tail behavior is consistent with the exponential
improvement proved in Section~4.

Of particular interest is the improvement in the uniform squared-tail
energy, since our construction minimizes only the integrated squared
tail. The results suggest that the proposed construction is also
effective for the uniform-error criterion.
}

\appendix
\small
\section{Auxiliary results for Section~\ref{sec:exponent}}\label{app:exponent}

\subsection{Reduction to the Eremenko--Yuditskii problem}

\begin{lemma}\label{app:ey-reduction}
For $0<d<b$, put
\[
 L=\sqrt{(b^2-d^2)/2},\qquad
 A=\frac{b^2+d^2}{b^2-d^2},\qquad u(z)=z^2/L^2-A.
\]
Let $I_A=[-A,-1]\cup[1,\infty)$ and $\Omega_A=\mathbb C\setminus I_A$.
Denote by $M_A$ its Martin function with pole at infinity, normalized
by $M_A(-r)\sim\sqrt r$ as $r\to\infty$, and put
$\eta_A=\max_{-1\le x\le1}M_A(x)$. Then
\[
 \epsilon_N(d,b)\asymp_{d,b}N^{-1/2}e^{-NL\eta_A}.
\]
\end{lemma}
\begin{proof}
First symmetrize an approximant $F$ by replacing it with
$(F(z)+F(-z))/2$, and then with the average of this function and its
complex conjugate at $\bar z$. Neither averaging increases the
error, changes the type bound, or destroys boundedness on $\R$.
We may therefore restrict to real even functions.

Since $F$ is even, its Taylor series contains only even powers,
so there is a unique entire function $f$ with $F=f\circ u$.
The growth bound in \eqref{entire-growth} gives, for each $\varepsilon>0$,
\[
 |f(w)|\le C_\varepsilon
 \exp\big((N+\varepsilon)L\sqrt{|w+A|}\big).
\]
Consequently $f\in{\cal E}^{(1/2)}_{NL}$. Conversely, if
$f\in{\cal E}^{(1/2)}_{NL}$, then
$\sqrt{|u(z)|}\le\sqrt{|z|^2/L^2+A}$ shows that $f\circ u$
has exponential type at most $N$.

The map $u$ sends $[-d,d]$ onto $[-A,-1]$ and
$\{|x|\ge b\}$ onto $[1,\infty)$. On these sets,
$\mathbf1_{[-d,d]}(x)=(1-\operatorname{sgn}(u(x)))/2$.
Any function $f$ with finite approximation error on $I_A$
gives an $F=f\circ u$ bounded on $E_{d,b}$, hence on all of $\R$
by continuity on the two compact gaps.
It follows, with the affine change $f\mapsto1-2f$, that
\begin{equation}\label{app:exact-EY}
 \epsilon_N(d,b)=\tfrac12 e_{NL}(A),\qquad
 e_\sigma(A):=\inf_{f\in{\cal E}^{(1/2)}_\sigma}
 \sup_{x\in I_A}|f(x)-\operatorname{sgn}(x)|.
\end{equation}

We now use Eremenko and Yuditskii \cite[Theorems 9.3--9.4]{ey}.
Their extremal error (equivalently, the infimum over type at most
$\sigma$, by the monotonicity in Theorem~9.3) satisfies
\[
 e_\sigma(A)\sim\sqrt{2/\pi}\,a_\sigma^{-1/2}e^{-a_\sigma},
 \qquad
 a_\sigma=\eta_A\sigma-G_A(D_\sigma,C_A)+c_A,
\]
where $C_A\in(-1,1)$ is the critical point of $M_A$,
$G_A$ is the Green function of $\Omega_A$, $c_A$ depends only on $A$,
and $D_\sigma\in[-\infty,-A)$ is selected by a harmonic-measure
condition. Only boundedness of this correction is needed.
Indeed, $G_A(x,C_A)$ is continuous for $x<-A$, vanishes
as $x\uparrow-A$, and tends to zero as $x\to-\infty$.
For the last assertion, domain monotonicity bounds it by the Green
function of $\mathbb C\setminus[1,\infty)$, which, under the map
$w\mapsto\sqrt{1-w}$ onto the right half-plane, is
\[
 \log\left|\frac{\sqrt{1-x}+\sqrt{1-C_A}}
 {\sqrt{1-x}-\sqrt{1-C_A}}\right|\longrightarrow0
 \quad(x\to-\infty).
\]
We assign the limiting value zero at $D_\sigma=-\infty$.
Thus $a_\sigma=\eta_A\sigma+O_A(1)$ and $\eta_A>0$.
Substituting this estimate into the cited theorem and then
\eqref{app:exact-EY} proves the assertion.
\end{proof}

\begin{lemma}\label{app:martin}
With the notation of Lemma~\ref{app:ey-reduction} and
\eqref{gamma}, one has $L\eta_A=\gamma(d,b)$.
\end{lemma}
\begin{proof}
Write $\Omega=\mathbb C\setminus E_{d,b}$.
In the upper half-plane choose the analytic branch
\[
 Q(z)=\sqrt{(z^2-d^2)(z^2-b^2)}
\]
that is positive on $(b,\infty)$ in the boundary limit. Define
\[
 \Theta(z)=\int_b^z\frac{\zeta^2-c^2}{Q(\zeta)}\,d\zeta,
 \qquad U(z)=\operatorname{Im}\Theta(z).
\]
The integrand is analytic in the upper half-plane and its
singularity at $b$ is integrable, so the primitive is well defined.
The choice of $c$ ensures
\[
 d<c<b,\qquad
 \int_d^b(s^2-c^2)w_{d,b}(s)\,ds=0.
\]
For $d<x<b$ the upper boundary value of $Q$ is
$i\sqrt{(x^2-d^2)(b^2-x^2)}$. Hence
\begin{equation}\label{app:gap}
 U(x)=\int_d^x(c^2-s^2)w_{d,b}(s)\,ds
 \quad(d\le x\le b).
\end{equation}
Here the constant of integration follows from $U(b)=0$ and the
zero gap integral. In particular $U(d)=U(b)=0$ and $U>0$ in the
gap: it increases up to $c$ and decreases thereafter.

The boundary values of $\Theta'$ on $E_{d,b}$ are real.
On $(-b,-d)$ the upper boundary value of $Q$ is the negative
of the corresponding positive-gap value (under $x\mapsto-x$).
Thus the imaginary boundary value on the negative gap is the
reflection of \eqref{app:gap}, and $U=0$ on all of $E_{d,b}$.
At infinity the branch has $Q(z)\sim z^2$. Expanding gives
\[
 \Theta'(z)=1+\frac{(d^2+b^2)/2-c^2}{z^2}+O(|z|^{-4}),
 \qquad
 \Theta(z)=z+K+O(|z|^{-1}),
\]
where $K\in\R$ because $\Theta$ is real on $(b,\infty)$.
In particular, uniformly in the closed upper half-plane,
\begin{equation}\label{app:growth}
 U(z)=\operatorname{Im}z+O(|z|^{-1})\qquad(|z|\to\infty).
\end{equation}
The real-axis boundary values of $U$ are nonnegative. On a large
upper semicircle of radius $R$, \eqref{app:growth} gives
$U\ge -C/R$. Applying the minimum principle on the half-disc
and then letting $R\to\infty$ yields $U\ge0$ throughout the
upper half-plane; the strong minimum principle yields $U>0$ there.

On the two open gaps, $\Theta'$ is purely imaginary, so the
Cauchy--Riemann equations give $\partial U/\partial y=0$ there.
Equivalently, $\Theta$ reflects across each gap with constant real
part. Hence even reflection of $U$ across the gaps is harmonic.
This extends $U$ to a positive harmonic function on $\Omega$
with zero boundary values on $E_{d,b}$. The symmetry
$\Theta'(-\bar z)=\overline{\Theta'(z)}$ and the real-axis boundary
values give $U(-\bar z)=U(z)$ in the upper half-plane. Reflection
then gives $U(-z)=U(z)$ on $\Omega$.

To identify the normalization, note that $u^{-1}(I_A)=E_{d,b}$:
if $u(z)$ is real then $z$ is real or purely imaginary, and for
nonzero purely imaginary $z$ one has $u(z)<-A$.
Therefore
\[
 m(w)=L^{-1}U\big(L\sqrt{w+A}\big),\qquad w\in\Omega_A,
\]
is well defined independently of the square-root branch, by evenness.
The branch point $-A$ lies on the boundary, so $m$ is harmonic
locally throughout $\Omega_A$. It is positive, vanishes continuously
on $I_A$, and by \eqref{app:growth}
\[
 m(-r)=L^{-1}U(iL\sqrt{r-A})\sim\sqrt r.
\]
By uniqueness of the normalized Martin function used in
\cite[Section~9]{ey}, $m=M_A$, i.e., $U(z)=L M_A(u(z))$.
Taking maxima on $[d,b]$, which maps onto $[-1,1]$, and using
\eqref{app:gap}, gives $L\eta_A=U(c)=\gamma(d,b)$.
\end{proof}

\begin{lemma}\label{app:strict}
For all $0<d<b$,
\[
 \gamma(d,b)>(b-d)/2.
\]
Moreover $\gamma$ is continuous on $\{(d,b):0<d<b\}$.
\end{lemma}
\begin{proof}
Let $U$ be as in Lemma~\ref{app:martin}. On the smaller domain
$\Omega_0=\mathbb C\setminus((-\infty,d]\cup[b,\infty))$,
define $U_0(z)=\operatorname{Im}\sqrt{(z-d)(z-b)}$ in the
upper half-plane, with branch positive for $z>b$, and extend
by even reflection across $(d,b)$. In particular,
\[
 U_0(x)=\sqrt{(x-d)(b-x)}\qquad(d<x<b).
\]
The difference $U-U_0$ is harmonic on $\Omega_0$, is
nonnegative on its boundary, and is positive on the boundary
segment $(-b,-d)$ since that segment is inside $\Omega$.
Moreover, the expansion
$\sqrt{(z-d)(z-b)}=z-(d+b)/2+O(|z|^{-1})$
and \eqref{app:growth} imply $U-U_0=O(|z|^{-1})$ at infinity.
Apply the minimum principle on $\Omega_0\cap\{|z|<R\}$
and let $R\to\infty$. The strong minimum principle then gives
$U>U_0$ throughout $\Omega_0$. At $x=(d+b)/2$,
\[
 \gamma(d,b)=\max_{[d,b]}U\ge U(x)>U_0(x)=(b-d)/2.
\]

For continuity, put $s(v)=\sqrt{d^2+(b^2-d^2)\sin^2 v}$,
$0\le v\le\pi/2$. Then $w_{d,b}(s)\,ds=dv/s(v)$ and
\[
 c^2=\frac{\int_0^{\pi/2}s(v)\,dv}{\int_0^{\pi/2}dv/s(v)},
 \qquad
 \gamma(d,b)=\int_0^{\pi/2}\frac{(c^2-s(v)^2)_+}{s(v)}\,dv,
\]
where $y_+=\max\{y,0\}$. Locally in $0<d<b$, the denominator
$s(v)$ is bounded away from zero. Continuity of both integrals
now follows from dominated convergence.
\end{proof}

\subsection{Transfer between uniform and mean-square approximation}

\begin{lemma}\label{app:weighted}
For each $0<\beta<\gamma_\delta$, there are real even
$F_n\in B_n$ such that
\begin{equation}\label{weighted}
 \biggl(\int_E(1+\omega^2)|F_n(\omega)-\mathbf1_D(\omega)|^2
 \,d\omega\biggr)^{1/2}\le C_{\delta,\beta}e^{-\beta n}.
\end{equation}
\end{lemma}
\begin{proof}
The uniform bound in Lemma~\ref{EY} does not by itself imply
square integrability on the unbounded stopband. We multiply the
uniform approximant by an entire cutoff, allocating a small fraction
of its type budget to this cutoff.

Choose $0<\theta<1$ such that $(1-\theta)\gamma_\delta>\beta$,
and set $k=\lfloor\theta n/2\rfloor$ and $m=n-2k$.
For sufficiently large $n$, $k\ge2$ and $m\ge(1-\theta)n$.
By Lemma~\ref{EY} and symmetrization, choose a real even
$H_m\in{\cal B}_m^\infty$ satisfying
\[
 \sup_E|H_m-\mathbf1_D|\le C_\delta m^{-1/2}e^{-m\gamma_\delta}.
\]
For a fixed $R>\delta+1$, introduce the cutoff
\[
 q_k(v)=Z_k^{-1}\biggl(\frac{\sin v}{v}\biggr)^{2k},
 \quad Z_k=\int_{\R}\biggl(\frac{\sin v}{v}\biggr)^{2k}dv,
 \qquad W_{k,R}(z)=\int_{-R}^R q_k(z-v)\,dv.
\]
Removable values are understood at zero. The function $q_k$
is nonnegative on $\R$, has integral one, and is entire
of exponential type at most $2k$. Integration over a fixed
finite interval preserves this type bound, so $W_{k,R}$
is real even and entire of type at most $2k$, and
$0\le W_{k,R}\le1$ on $\R$.

We need two estimates for the cutoff. On
$|v|\le k^{-1/2}$, $\sin v/v\ge1-1/(6k)$, so
$Z_k\ge C k^{-1/2}$. Consequently, for $r>1$,
\begin{equation}\label{app:q-tail}
 \int_{|v|\ge r}q_k(v)\,dv
 \le C\sqrt{k}\int_r^\infty v^{-2k}\,dv
 \le C r k^{-1/2}r^{-2k}.
\end{equation}
For $|\omega|\le\delta$, the integration interval
$[\omega-R,\omega+R]$ contains $[-(R-\delta),R-\delta]$;
therefore
\[
 \sup_D|1-W_{k,R}|\le C_R k^{-1/2}(R-\delta)^{-2k}.
\]
Also $\int v^2 q_k(v)\,dv\le C$ uniformly for $k\ge2$:
on $|v|\le2$ use $v^2\le4$, and on $|v|>2$ use
$q_k(v)\le C\sqrt{k}|v|^{-2k}$ and integrate.
Since $W_{k,R}^2\le W_{k,R}$, Tonelli's theorem yields
\[
 \int_{\R}(1+\omega^2)W_{k,R}(\omega)^2\,d\omega
 \le\int_{-R}^R\int_{\R}(1+(v+t)^2)q_k(v)\,dv\,dt
 \le C_R .
\]

Now set $F_n=H_m W_{k,R}$. The types add, giving type at most
$m+2k=n$. Boundedness of $H_m$ on $\R$ and the last estimate
give $F_n\in B_n$. On $E$, decompose the error as
\[
 F_n-\mathbf1_D=(H_m-\mathbf1_D)W_{k,R}
                    +\mathbf1_D(W_{k,R}-1).
\]
The first term is controlled by the uniform approximation error
times the weighted norm of $W_{k,R}$, and the second by the
cutoff error on the compact passband. The triangle inequality
gives
\[
 \biggl(\int_E(1+\omega^2)|F_n-\mathbf1_D|^2\,d\omega\biggr)^{1/2}
 \le C_{\delta,R}\bigl(m^{-1/2}e^{-m\gamma_\delta}
           +k^{-1/2}(R-\delta)^{-2k}\bigr).
\]
The first term is $O(e^{-\beta n})$ by the choice of $\theta$.
Choose $R$ so large that $\theta\log(R-\delta)>\beta$; since
$2k\ge\theta n-2$, the second term has the same bound.
For the finitely many remaining $n$, take $F_n=0$ and enlarge
the constant. This proves \eqref{weighted}.
\end{proof}

\begin{lemma}\label{app:sample}
Suppose $F\in B_n$ is real and even, and
$I=\int_E(1+\omega^2)|F-\mathbf1_D|^2\,d\omega<\infty$.
Let $\phi_F$ have normalized response $1$ on $D$, $F$ on $S$,
and $0$ off $I_\Delta$. Then $\phi_F\in{\cal A}_\delta$ and
\[
 \int_{|t|\ge n}|\phi_F(t)|^2\,dt\le I/(2\pi),
 \qquad Q_n(\phi_F)\le C I.
\]
\end{lemma}
\begin{proof}
Admissibility follows from Lemma~\ref{admissible}.
Put $g={\cal F}^{-1}(F/\sqrt{2\pi})$ and $u=\phi_F-g$.
The Paley--Wiener theorem gives $\operatorname{supp}g\subset[-n,n]$.
The normalized Fourier transform of $u$ equals $\mathbf1_D-F$
on $E$ and vanishes on $S$. By Plancherel,
$\|u\|_{H^1(\R)}^2=I/(2\pi)$, with the norm
$\|u\|_{H^1}^2=\|u\|_2^2+\|u'\|_2^2$.
In particular $g=\phi_F-u\in H^1(\R)$ since $\phi_F$ is
bandlimited. Its continuous representative is zero at and outside
$\pm n$. Hence $u(t)=\phi_F(t)$ for $|t|\ge n$, giving the
continuous-tail estimate.

For any $x\in\R$, consider the intervals
$I_j=[x-j-1/2,x-j+1/2]$, $j\in\Z$. The one-dimensional
Sobolev estimate on a unit interval gives
\[
 |u(x-j)|^2\le C\int_{I_j}(|u|^2+|u'|^2).
\]
For completeness, choose a point $y\in I_j$ with
$|u(y)|^2\le\int_{I_j}|u|^2$ and use
$|u(x-j)|\le |u(y)|+\int_{I_j}|u'|$ followed by Cauchy--Schwarz.
Summing, as the intervals tile $\R$ up to endpoints, gives
$\sum_{j\in\Z}|u(x-j)|^2\le C\|u\|_{H^1}^2$.
For $x\in[0,1]$ and $j\notin J_n$ we have $|x-j|\ge n$, so
$\phi_F(x-j)=u(x-j)$. Taking the supremum gives the claimed
bound on $Q_n$.
\end{proof}

\begin{lemma}\label{app:lower}
For every $0<s<\delta$ and every $n\ge1$,
\[
 \epsilon_n(\delta-s,\Delta+s)\le
 \sqrt{\pi/s}\,\sqrt{\Lambda_{n,\delta}} .
\]
\end{lemma}
\begin{proof}
Let $v_s=(2s)^{-1}\mathbf1_{[-s,s]}$, so $\int v_s=1$ and
$\|v_s\|_2=(2s)^{-1/2}$. For $F\in B_n$ define
$G(z)=\int_{-s}^s F(z-y)v_s(y)\,dy$. This function is entire
of exponential type at most $n$ by \eqref{entire-growth} and
integration over a compact interval. It is bounded on $\R$ by
Cauchy--Schwarz, so $G\in{\cal B}_n^\infty$.

If $|x|\le\delta-s$, all $x-y$ with $|y|\le s$ belong to $D$.
If $|x|\ge\Delta+s$, all belong to the original stopband.
On either shrunken prescribed band, the target is constant on
the averaging interval: one on the passband and zero on the
stopband. Thus Cauchy--Schwarz gives
\[
 \sup_{E_{\delta-s,\Delta+s}}
 |G-\mathbf1_{[-\delta+s,\delta-s]}|
 \le (2s)^{-1/2}\|F-\mathbf1_D\|_{L^2(E)}.
\]
Take the infimum over $F\in B_n$ and apply \eqref{equivalence}.
\end{proof}

\section*{Declaration of AI use}

The research problem and the principal mathematical ideas were
formulated by the authors. OpenAI's ChatGPT (GPT-6.2-Sol) was used
to assist with literature searches, language editing, the exploration
of certain mathematical constructions, and numerical experiments.
Specifically, ChatGPT suggested relating the optimization problem
\eqref{equiv} to the best uniform approximation of
$\operatorname{sgn}(x)$ by entire functions as studied by Eremenko
and Yuditskii \cite{ey}, and assisted in developing and organizing
the proofs of Lemma~\ref{EY} and Theorem~\ref{main}.
It also assisted in implementing the numerical experiments.
The authors have checked all mathematical results and arguments
presented in this work, carefully reviewed and revised the
AI-assisted material, and take full responsibility for the accuracy,
originality, and integrity of the final manuscript.


\begin{thebibliography}{99}
\setlength{\itemsep}{0pt}

\bibitem{alhammali}
H. Al-Hammali and A. Faridani,
Uniform and non-uniform sampling of bandlimited functions at
minimal density with a few additional samples,
\emph{Sampl. Theory Signal Process. Data Anal.}
\textbf{21} (2023), Article~2.

\bibitem{bhandari}
{A. Bhandari, F. Krahmer, and R. Raskar,
On unlimited sampling and reconstruction,
\emph{IEEE Trans. Signal Process.} \textbf{69} (2021), 3827--3839.}

\bibitem{chenlinzhang}
L. Chen, R. Lin, and H. Zhang,
Sharp error asymptotics and shape-parameter optimization for
Shannon sampling with generalized Kaiser--Bessel windows,
preprint, 2026.

\bibitem{chenzhang}
L. Chen and H. Zhang,
Sharp exponential bounds for the Gaussian regularized
Whittaker--Kotelnikov--Shannon sampling series,
\emph{J. Approx. Theory} \textbf{245} (2019), 73--82.

\bibitem{ey}
A. Eremenko and P. Yuditskii,
Polynomials of the best uniform approximation to
$\operatorname{sgn}(x)$ on two intervals,
\emph{J. Anal. Math.} \textbf{114} (2011), 285--315.
See also arXiv:1008.3765, Section~9, Theorem~9.4
(numbering in the arXiv version).

\bibitem{hz}
W. Huang and H. Zhang,
Sharp rates for optimal recovery of bandlimited functions
from localized oversampling,
arXiv:2611.11461, 2026.

\bibitem{jagerman}
D. Jagerman,
Bounds for truncation error of the sampling expansion,
\emph{SIAM J. Appl. Math.} \textbf{14} (1966), 714--723.

\bibitem{jerri}
{A. J. Jerri,
The Shannon sampling theorem---Its various extensions and
applications: A tutorial review,
\emph{Proc. IEEE} \textbf{65} (1977), 1565--1596.}

\bibitem{kpt}
M. Kircheis, D. Potts, and M. Tasche,
On regularized Shannon sampling formulas with localized sampling,
\emph{Sampl. Theory Signal Process. Data Anal.}
\textbf{20} (2022), Article~20.

\bibitem{kpt25}
M. Kircheis, D. Potts, and M. Tasche,
Some remarks on regularized Shannon sampling formulas,
\emph{BIT Numer. Math.} \textbf{65} (2025), Article~40.

\bibitem{knab}
J. J. Knab,
The sampling window,
\emph{IEEE Trans. Inform. Theory} \textbf{29} (1983), 157--159.

\bibitem{Micchelli-Xu-Zhang}
C. A. Micchelli, Y. Xu, and H. Zhang,
Optimal learning of bandlimited functions from localized sampling,
\emph{J. Complexity} \textbf{25} (2009), 85--114.

\bibitem{naaman}
{H. Naaman, N. I. Bernardo, A. Cohen, and Y. C. Eldar,
Time encoding quantization of bandlimited and finite-rate-of-innovation
signals, \emph{IEEE Access} \textbf{13} (2025), 184745--184761.}

\bibitem{qian}
L. Qian,
On the regularized Whittaker--Kotel'nikov--Shannon sampling formula,
\emph{Proc. Amer. Math. Soc.} \textbf{131} (2003), 1169--1176.

\bibitem{slepian}
D. Slepian and H. O. Pollak,
Prolate spheroidal wave functions, Fourier analysis
and uncertainty---I,
\emph{Bell System Tech. J.} \textbf{40} (1961), 43--63.

\bibitem{slepian65}
{D. Slepian,
Some asymptotic expansions for prolate spheroidal wave functions,
\emph{J. Math. Phys.} \textbf{44} (1965), 99--140.}

\bibitem{unser}
{M. Unser,
Sampling---50 years after Shannon,
\emph{Proc. IEEE} \textbf{88} (2000), 569--587.}

\end{thebibliography}
\end{document}